\documentclass[a4paper,11pt]{article}
\usepackage{jinstpub} 
\usepackage{lineno}
\usepackage{url}

\usepackage{amsmath}
\usepackage{siunitx}

\title{Development and Characterization of Gadolinium-Doped Water-Based Liquid Scintillator for Scalable Particle Detectors}

\affiliation[1]{Brookhaven National Laboratory, Upton, NY 11973, USA}
\affiliation[2]{University of California at Berkeley, Berkeley, CA 94720-7300, USA}
\affiliation[3]{Lawrence Berkeley National Laboratory, CA 94720-8153, USA}
\affiliation[4]{Bronx Community College, Bronx, NY 10453, USA}
\affiliation[5]{University of Alabama, Tuscaloosa, AL 35487, USA}

\author[1]{R.~Rosero,}
\author[1,4]{C.~Reyes,} 
\author[2,3]{T.~Kaptanoglu,}
\author[2,3]{E.~Callaghan,}
\author[1]{S.~Gokhale,} 
\author[1]{R.~Diaz Prerez,} 
\author[1,4]{S.~Hans,} 
\author[1]{G.~Yang,}
\author[1,5]{P. Kumar,} 
\author[1]{M.V.~Diwan,}
\author[2,3]{G.D.~Orebi~Gann,} 
\author[5]{J.J. Wang,} 
\author[1]{D.M.~Asner,}
\author[1*]{M.~Yeh\note[*]{Corresponding author: yeh@bnl.gov}}

\abstract{We report on the formulation and characterization of a Gadolinium-doped Water-based Liquid Scintillator (GdWbLS). The addition of a scintillating component to the Gd-doped water medium enhances the photon yield and enables the detection of particles below the Cherenkov threshold. Incorporating gadolinium provides a target for neutron capture with a high cross section, short capture time, and that provides a distinct high-energy gamma cascade as a signature, substantially increasing neutron detection efficiency and enabling improved detection of inverse beta decay and other neutron-producing processes. 
The optical and radiative properties, including absorption and scattering behavior, light yield, fluorescence excitation and emission spectra, decay-time profile, gadolinium-loading capacity, and chemical stability, are characterized in detail. 
The enhanced light yield and long attenuation length of GdWbLS suggest its potential for large, cost-effective antineutrino detectors for nonproliferation applications, as well as for next-generation neutrino and rare-event experiments through tailored detector designs.} 


\hypersetup{hidelinks}

\begin{document}

\maketitle
\setlength{\parskip}{0pt} 

\flushbottom

\section{Introduction}
\label{sec:intro}

Neutrino research has progressed steadily over several decades of detector development, demonstrating that antineutrinos can be effectively detected through the charged-current inverse beta-decay (IBD) process. The delayed neutron signal from this reaction can be further enhanced by the introduction of neutron-capture isotopes such as gadolinium (Gd), boron (B), or lithium (Li). Measurement of antineutrino flux using such technologies has been successfully demonstrated by recent reactor antineutrino experiments~\cite{Dayabay:2012obs, propsect:2019lithium}.

The use of a liquid scintillator as a detection medium for neutrino experiments dates back to pioneering work by Frederick Reines and Clyde Cowan~\cite{Cowan:1953}, who achieved the first successful detection of neutrinos in the 1950s using a liquid scintillator detector. Their groundbreaking experiment established the foundation for subsequent neutrino studies employing liquid scintillation technology. In recent years, the Borexino~\cite{BOREXINO:2021xzc} and SNO+~\cite{SNO:2023cnz} collaborations have advanced the field by demonstrating directional sensitivity in large-scale liquid scintillator detectors. Using the time separation between Cherenkov and scintillation light, these experiments have achieved improved directional reconstruction and particle discrimination—opening new possibilities for precision neutrino measurements.

Despite these achievements, the use of pure liquid scintillators in kiloton-scale detectors presents several practical challenges. The high material and operating costs, as well as the extensive liquid handling required for such large systems, can be prohibitive. In addition, ensuring chemical and fire safety in confined underground environments adds further complexity. Although next-generation experiments such as \textsc{Theia}~\cite{Theia:2019non} hold the promise of unprecedented sensitivity to neutrino properties, the practical challenges associated with a pure liquid scintillator motivate the exploration of alternative, safer and more economical detection media.

Water has long served as an effective detection medium in neutrino experiments such as Super-Kamiokande and SNO, where it is used as a Cherenkov radiator. The concept of combining water with scintillating organic molecules to form a {Water-based Liquid Scintillator (WbLS)} was first proposed by Yeh \textit{et al.}~\cite{YEH201151}. This innovative hybrid medium blends organic scintillators and water into a homogeneous mixture, enabling the simultaneous detection of Cherenkov and scintillation light. The tunable composition of WbLS allows optimization of light yield and time profile for diverse physics objectives, including neutrino oscillations, veto regions for dark matter searches, and low-energy neutrino interactions. The hybrid approach combines the directionality of Cherenkov light with the low-energy threshold of scintillation, offering scalable scintillator technology for next-generation liquid detectors.

In addition to its hybrid detection capability, WbLS offers key advantages in cost, safety, and environmental suitability, making it feasible for kiloton-scale deployment. Moreover, WbLS can be doped with various metallic isotopes to enhance the detection sensitivity for specific physics goals~\cite{buck_2016, Theia:2019non}. Importantly, the WbLS system enables the introduction of hydrophilic metal ions at an efficiency of nearly 100\% without the need for complexation or chelation chemistry—representing a transformative advance over conventional metal-loaded liquid scintillators. Recent developments have demonstrated the successful incorporation of lithium in pulse-shaped discriminating WbLS formulations~\cite{propsect:2019lithium}.

In this paper, we present the formulation and characterization of a {gadolinium-doped WbLS (GdWbLS)} that achieves sufficient light yield and optical transparency for large-scale neutrino detectors. Although its photon yield is lower than that of a pure liquid scintillator, the superior absorption length of water—as demonstrated in Super-Kamiokande and SNO—can compensate to yield an acceptable photoelectron response in kiloton-scale systems. The chemical stability of GdWbLS has been evaluated through continuous bench-top monitoring over three years and validated against measurements from ton-scale prototypes~\cite{BNL1t2024, SANDI:2024}. Its tunable time profile and excitation–emission characteristics are examined using fluorescence spectroscopy. By addressing current limitations and exploring new applications, this work demonstrates the potential of GdWbLS as a robust detection medium capable of driving future breakthroughs in next-generation particle experiments~\cite{Yeh2026WbLS}.

\section{Formulation}
\label{sec:detector}

The Water-based Liquid Scintillator is produced by encapsulating the liquid scintillator (LS) within nanometer-scale micelles using surfactant chemistry similar to that found in detergents. Each surfactant molecule contains a hydrophilic head and a hydrophobic tail, which together surround the oil-like LS droplets to form stable micelles. These micelles enable LS to dissolve homogeneously in an otherwise immiscible medium such as water. 

A new formulation has been developed to achieve rapid and uniform emulsification of LS in water while minimizing light scattering from the liquid-liquid interfacial tension. This WbLS mixture consists of a blend of modified surfactants, a primary fluor (2,5-diphenyloxazole, PPO) and a liquid scintillator based on di-isopropylnaphthalene (DIN). All components are commercially available and purified by thin-film vacuum distillation, ion-exchange chromatography, and/or recrystallization prior to blending. The purified ingredients are mixed with water to produce a stable, homogeneous detector medium suitable for a wide range of applications.

The scalability and stability of this WbLS formulation have been demonstrated through multiple prototype deployments, including a one ton WbLS testbed commissioned at BNL~\cite{Gwon2026WbLS} and a 400-liter SANDI tank installed within the ANNIE detector at Fermilab~\cite{SANDI:2024}. Both large-scale tests confirmed an enhancement in photon yield, due to the scintillation contribution in addition to Cherenkov light, and demonstrated chemical stability over several months of operation. 
The one-ton testbed further showed that large-volume production can be achieved using an in-situ {sequential mixing scheme}, in which the organic components are injected directly into a pre-filled water tank and mixed using a closed-loop circulation system. The concentration of LS in water can be precisely controlled in sequential stages with different mass ratios. The WbLS medium was observed to reach complete homogeneity in approximately 20~minutes of mixing per ton of liquid~\cite{BNL1t2024}. The SANDI deployment demonstrated the additional robustness of the WbLS formulation through multiple engineering processes including packing, storage, transportation, and redeployment~\cite{SANDI:2024}. 

The same formulation is currently deployed in a 30-ton WbLS demonstration facility at BNL, where a large-scale Gd-water purification system and a nanofiltration module are integrated for in-situ circulation and purification tests. This serves as a feasibility demonstration for future kiloton-scale detector deployment. The initial WbLS run on the 30-ton Demonstrator employs only a self-developed {Sequential Exchange Array (SEA)} designed as a stand-alone purification unit capable of removing metallic leaching products (e.g. iron and chromium) from stainless-steel vessels without depleting the components of Gd or LS~\cite{BNL30t2026} . 

\begin{figure}[t]
    \centering
    \includegraphics[width=0.8\textwidth]{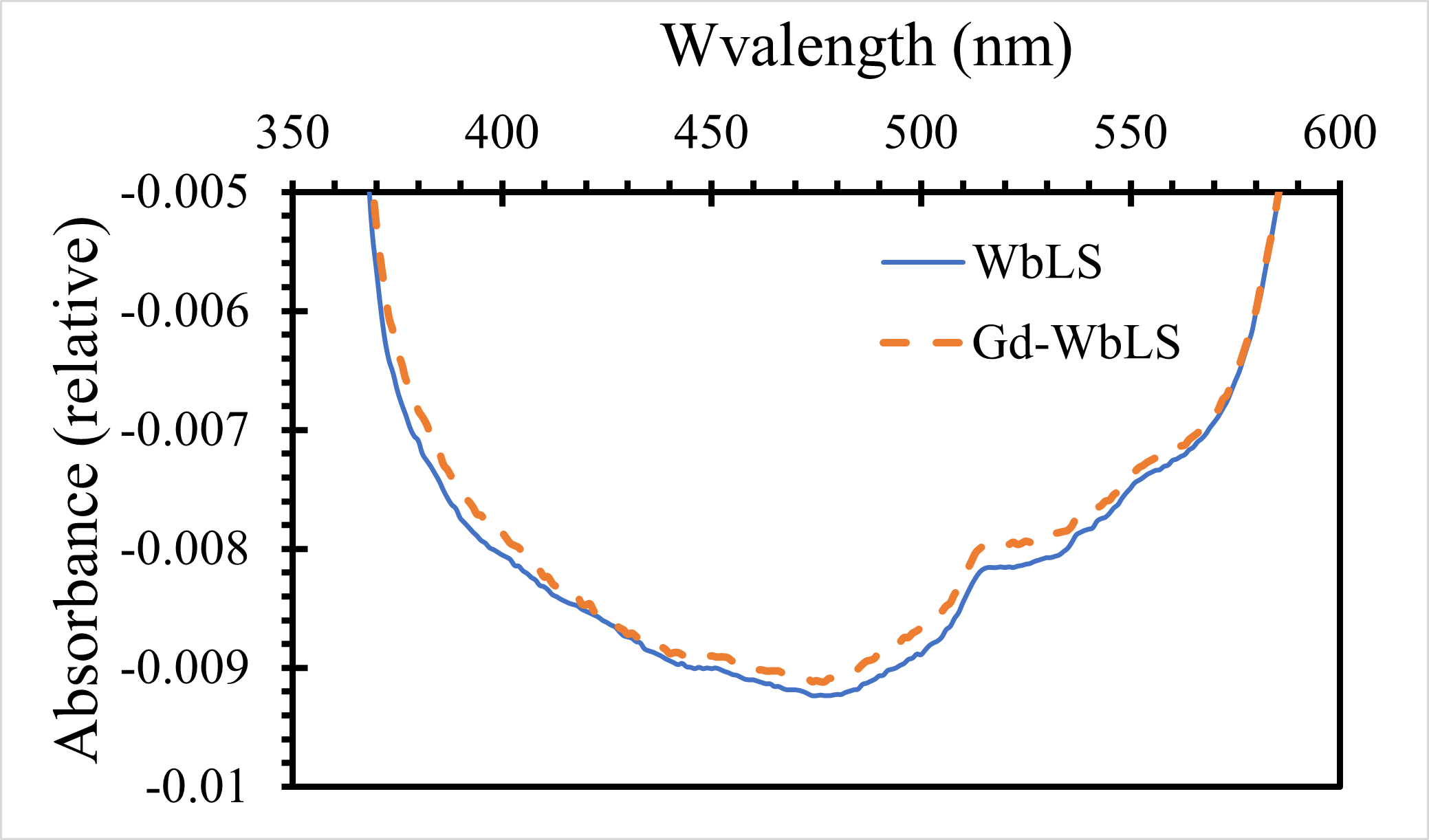}
    \caption{Comparison of the absorbance spectra of WbLS with and without loading of gadolinium. 
    }
    \label{fig:UV_wbls_wandout_gd}
\end{figure}

\begin{figure}[t]
    \centering
    \includegraphics[width=0.7\textwidth]{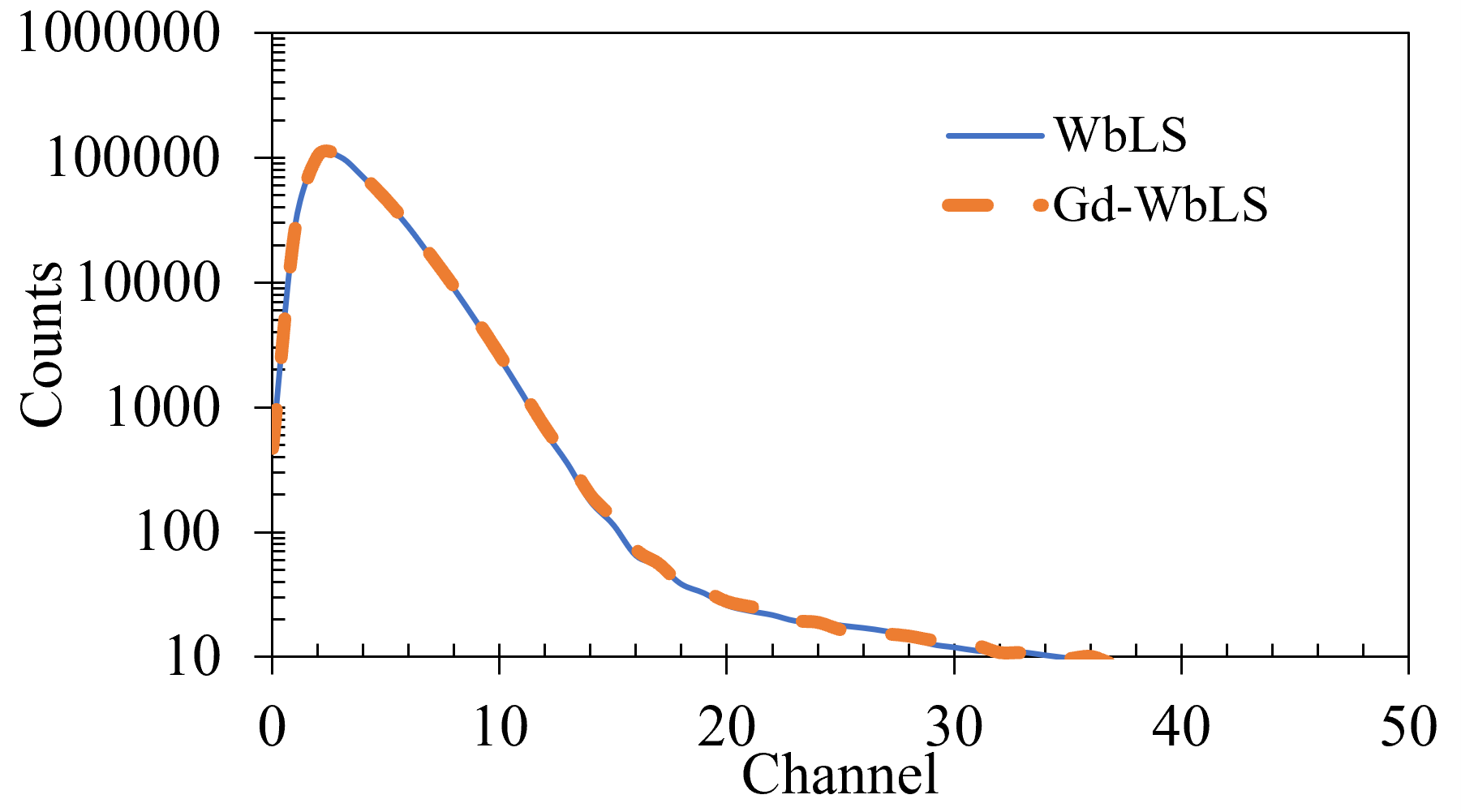}
    \caption{Comparison of the light yields of WbLS with and without gadolinium loading, measured using Compton-scattered electrons from a \(^{137}\)Cs source.}
        \label{fig:ly_Gdwbls}
\end{figure}

This WbLS formulation has been shown to tolerate gadolinium sulfate concentrations up to 0.65\% by mass without adverse effects on manufacturability or performance. The Gd-loaded WbLS (GdWbLS) can be prepared using the same in-situ sequential mixing technique to achieve homogeneous blending of LS within a Gd-doped water medium. Comparative measurements of the optical and scintillation properties were performed for WbLS with and without Gd addition. The optical absorbance of a sample of 0.1\% GdWbLS was measured relative to a Gd-free control using a Shimadzu UV–Vis spectrometer, as shown in Fig.~\ref{fig:UV_wbls_wandout_gd}. The relative light yield was measured using a Beckman LS6500 coincidence scintillation counter (Fig.~\ref{fig:ly_Gdwbls}), equipped with a $^{137}$Cs $\gamma$ source, two photomultiplier tubes operating in coincidence mode, and a multichannel analyzer. The results indicate that the light yield of GdWbLS is statistically indistinguishable from that of the corresponding Gd-free WbLS, confirming that gadolinium loading does not degrade optical or scintillation performance.

\section{Optical Model: Absorption and Scattering}
\label{sec:optical}

The optical transparency of a detector medium is a critical parameter in the design of large-scale optical detectors, particularly those at the kiloton scale. Light signals produced by interactions of incident particles within the detector must traverse many tens of meters through the medium without significant attenuation or scattering losses. In the synthesis of WbLS, ultrapure 18~M$\Omega$ cm water was used as the base solvent . This high-purity WbLS has shown no observable degradation either during multi-year bench-top monitoring since production or over many months of operation in ton-scale acrylic vessels, without requiring in-situ purification.

The {attenuation coefficient} is a key parameter to quantify optical transparency. 
The energy value reflects both the efficiency of photon transport and the degree of color impurities in the liquid. 
Several experimental methods have been developed to measure attenuation in high-purity liquids, including long-arm optical setups with pathlengths of several meters. 
Among these, the {Beer–Lambert law} provides a direct and accurate means to determine attenuation within a given range of wavelengths. 
In this approach, the absorbance $A$ of a sample is measured as a function of the optical pathlength $b$ and is proportional to the molar extinction coefficient ($\epsilon$) of the substance and the concentration ($C$) of the absorbing species:  

\[A= bC\epsilon\] 

The attenuation coefficient at a given wavelength, calculated using a logarithmic function, is defined as \[u= 2.302\times{C\epsilon}\]

As described in Sect.~\ref{sec:detector}, the WbLS used in this study consists of approximately 1\% LS uniformly emulsified in 99\% purified water. 
Attenuation measurements were conducted using GdWbLS samples prepared with and without fluors, relative to a pure water reference. 

\begin{figure}[t]
    \centering
    \includegraphics[width=0.9\textwidth]{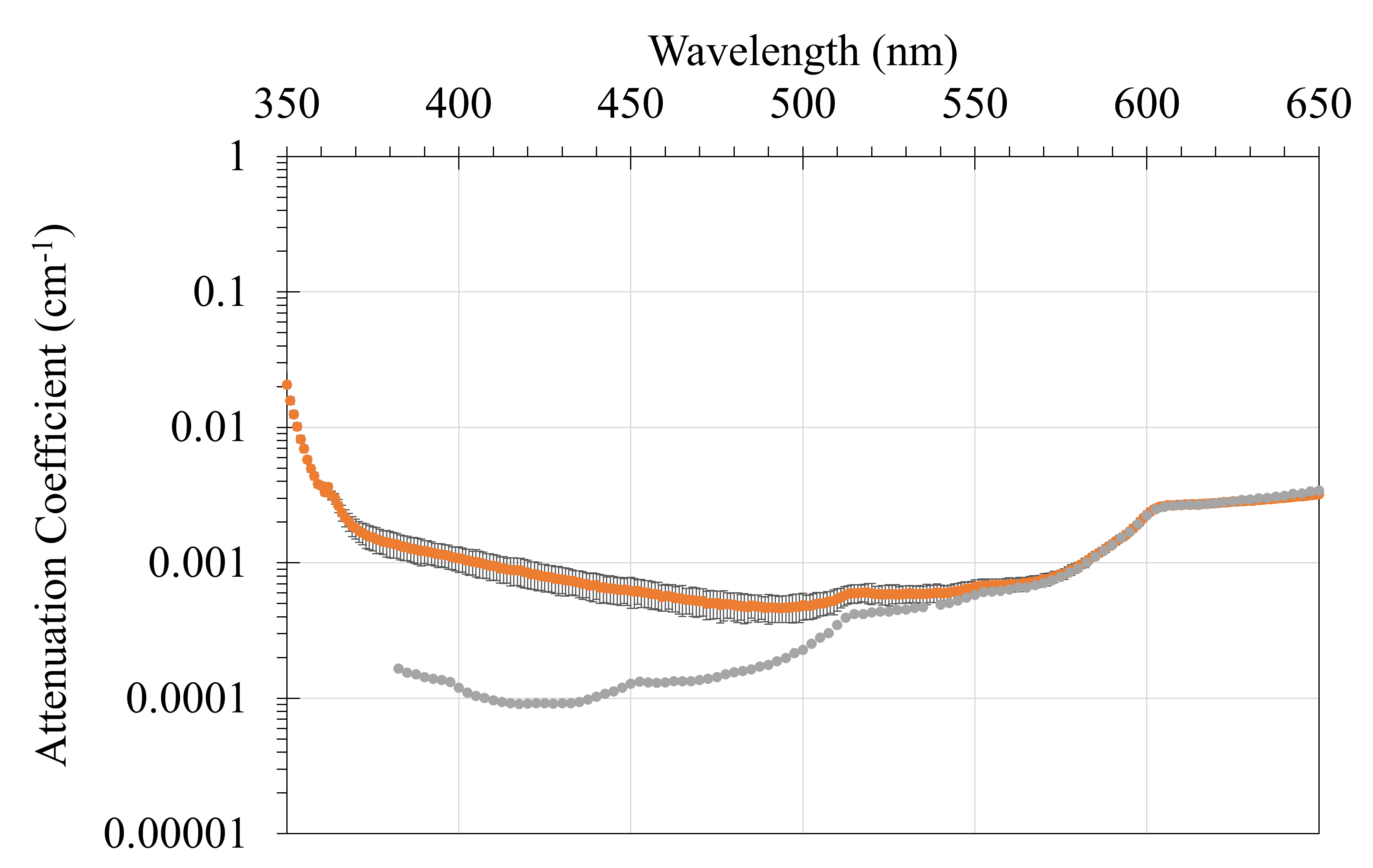}
    \caption{Wavelength-dependent attenuation coefficient of GdWbLS (orange), compared to those of deionized water reported by Pope and Fry (gray)~\cite{FRY:1991a, FRY:1991b}. Error bars were calculated from six repeated, optical pathlength measurements. Relative uncertainties are smaller in regions of strong attenuation and increase to approximately 20–30\% in the low-attenuation region at 400–500 nm, where instrumental sensitivity limits measurement precision.
    }
    \label{fig:u_wbls}
\end{figure}

The absorbance of each sample was measured using a Shimadzu UV–Vis spectrometer at optical pathlengths of 1, 3, 5, 7, and 10~cm. The wavelength-dependent attenuation coefficients were extracted from linear fits of the absorbance versus optical pathlength according to the Beer–Lambert relation. Measurement uncertainties were evaluated from six repeated measurements. The results are shown in Fig.~\ref{fig:u_wbls}, together with the pure-water absorption coefficients measured by Pope and Fry using an integrating cavity technique~\cite{FRY:1991a, FRY:1991b}.

The attenuation coefficient $\mu$ is the sum of the wavelength-dependent coefficients {absorption} ($\mu_a$) and {scattering} ($\mu_s$):  

\[
\mu = \mu_a + \mu_s .
\]

Each term is expressed in units of inverse distance (\si{\per\centi\meter}), representing the fractional loss of light intensity per unit pathlength. 
In this work, by combining a scattering model with Beer–Lambert absorption analysis, we present a new approach to determine the wavelength-dependent absorption coefficient of the liquid. 
The details of this combined modeling and measurement technique are discussed in the following sections.

\subsection{Scattering Coefficients}
\label{sec:scattering}

Light scattering in a liquid medium depends on several physical characteristics of the scattering centers, including their size, shape, and composition. In the visible-light regime relevant to large optical detectors, two principal models describe elastic scattering processes: {Rayleigh} and {Mie} scattering. Rayleigh scattering occurs when the scattering centers are significantly smaller than the wavelength of the incident light (typically less than one-tenth of $\lambda$) and results in no loss of photon energy or change in wavelength. In contrast, Mie scattering dominates when the scattering centers are comparable to or larger than the wavelength of light. 
Given that the micelles in GdWbLS are nanometer-scale and that the scattering process exhibits a strong wavelength dependence, the overall scattering behavior in WbLS is determined to be dominated by the Rayleigh regime.

Scattering measurements were performed using a PTI QuantaMaster-8000 fluorescence spectrometer. 
The instrument directs monochromatic light from a \SI{75}{\watt} xenon lamp onto a liquid sample contained in a quartz cell, using a combination of asymmetric Czerny–Turner monochromators, slits, and lenses to minimize beam divergence. 
The intensity of scattered light is detected by a cooled photomultiplier tube (PMT). 
Scattered photons enter the PMT through an optical system comprising a lens, a slit, and a monochromator. 
For each wavelength of the incident beam, the scattered-light intensity was recorded and the resulting spectrum was analyzed. 
The area under the Gaussian peak corresponds to the total number of photons collected during the acquisition period, while the peak height represents the maximum scattering intensity. 
As expected, the measured scattered-light intensity decreases with increasing wavelength.

The {scattering length} of the GdWbLS was determined using an approach derived from the \textit{Einstein–Smoluchowski} theory, applied to the measured wavelength-dependent scattering intensities. 
Data analysis followed the methodology described by Gokhale \textit{et al.}~\cite{Sas2021}. 
The wavelength-dependent scattering intensity curves obtained from the GdWbLS samples were used to extract the corresponding scattering coefficients.

\begin{figure}[t]
    \centering
    \includegraphics[width=0.7\textwidth]{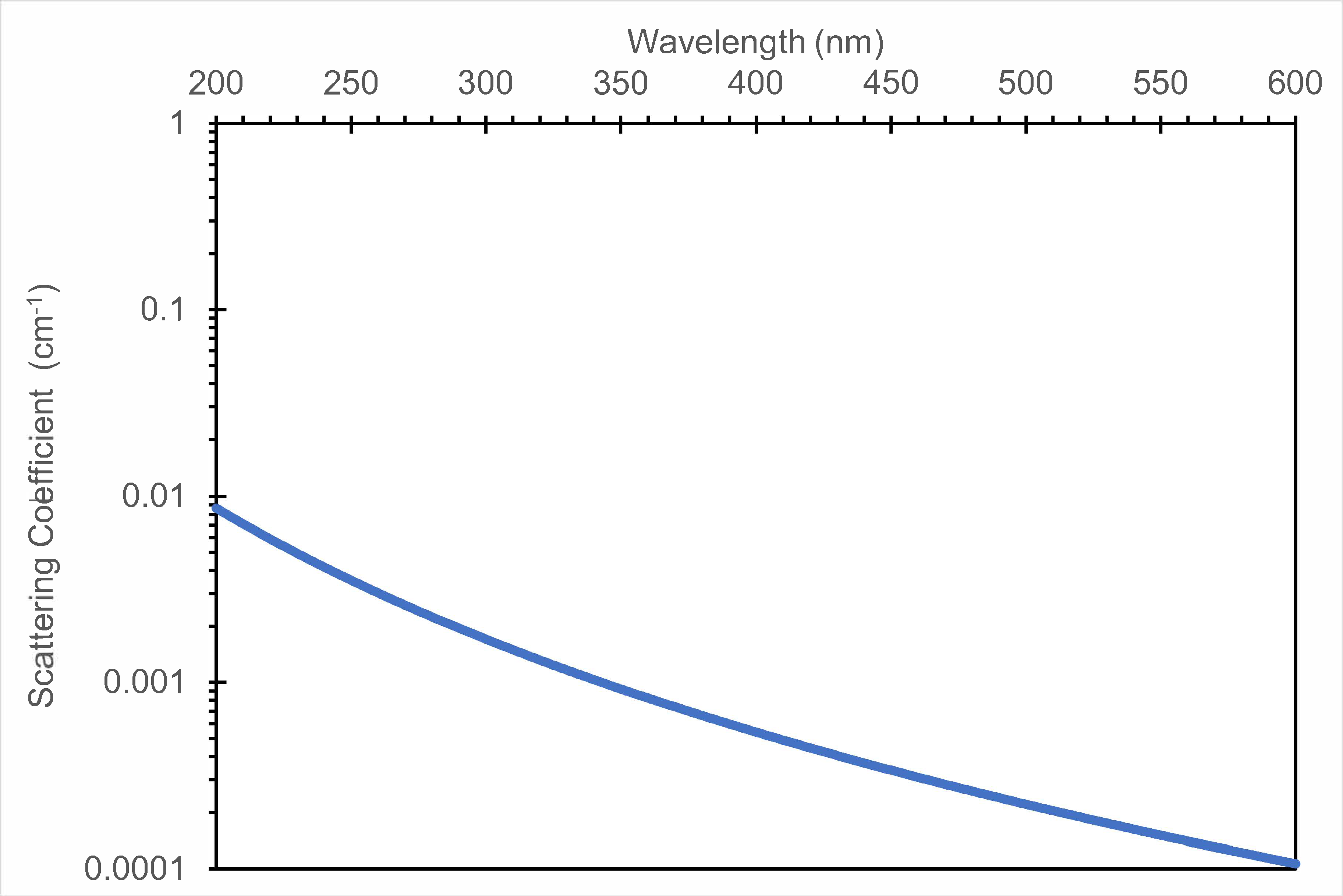}
    \caption{The Rayleigh scattering of GdWbLS extracted from the measured values in the range of 400-500 nm.}
    \label{fig:scat_wbls}
\end{figure}

Rayleigh scattering in GdWbLS can arise from refractive-index contrasts between the organic and aqueous regions of the micellar structure. In the Rayleigh regime, where the particles or micelles are much smaller than the wavelength of light, the scattering cross section scales as \(\sigma \propto r^6/\lambda^4\) for a fixed refractive-index contrast. Larger micelles therefore produce stronger scattering, while the addition of gadolinium does not produce any measurable adverse effect on the scattering characteristics. The wavelength-dependent scattering coefficient of GdWbLS is shown in Fig.~\ref{fig:scat_wbls}.

\subsection{Absorption Coefficients}
\label{sec:absorption}

The {absorption coefficient} quantifies the fraction of incident light absorbed as it traverses the body of the GdWbLS medium. 
In this work, the overall absorption coefficient of the scintillating mixture is interpreted as the sum of the absorptivities of all individual components within the organic phase of 1\% of the GdWbLS formulation. 

To determine the contribution of absorption, the GdWbLS scattering coefficient obtained from Fig.~\ref{fig:scat_wbls} was subtracted from the measured attenuation coefficient of the complete GdWbLS mixture. The small residual absorption demonstrates that optical attenuation is dominated by scattering over the wavelength range studied.

\begin{figure}[t]
    \centering
    \includegraphics[width=0.7\textwidth]{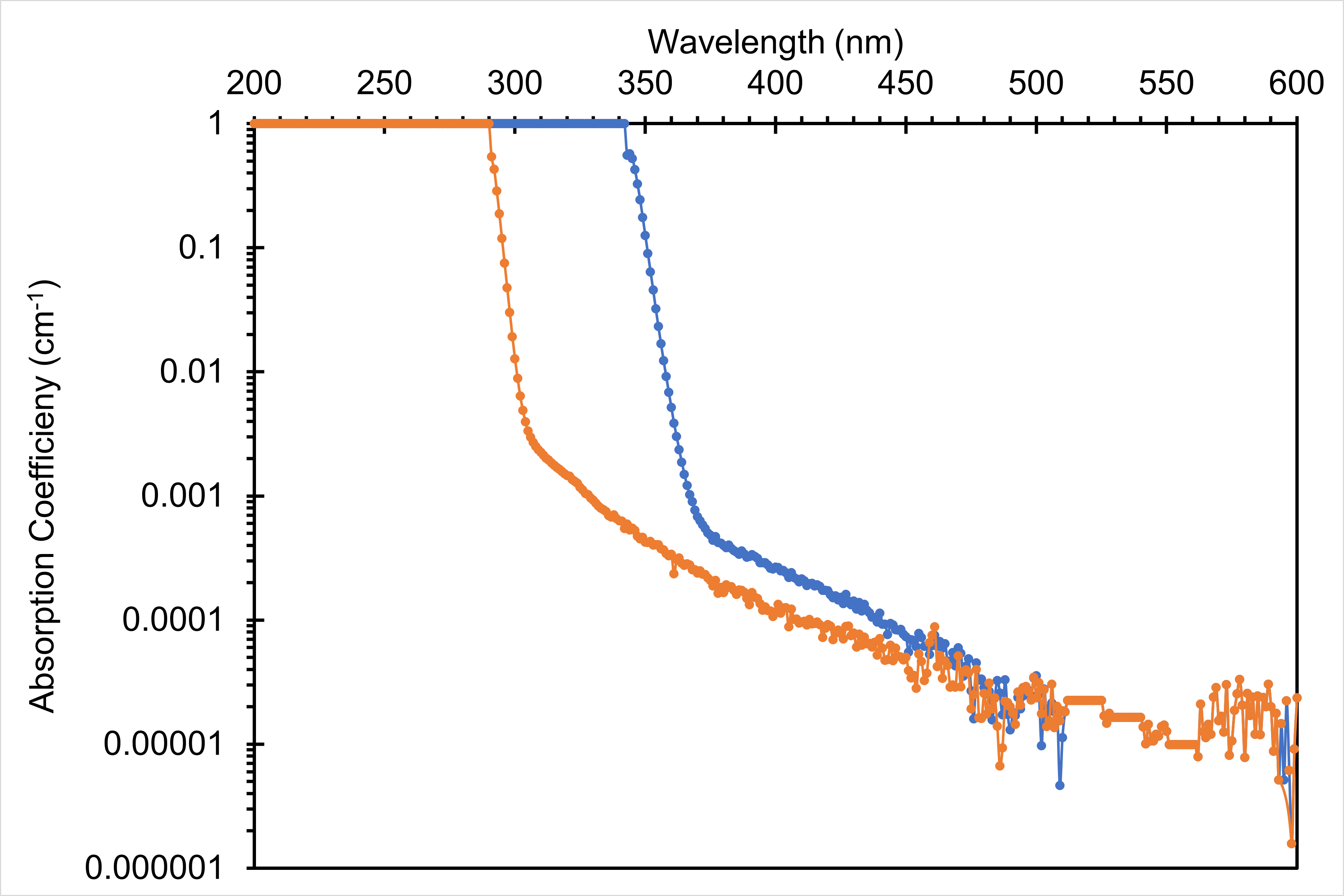}
    \caption{
    Wavelength-dependent absorption coefficient of GdWbLS samples with (blue) and without PPO (orange). 
    PPO absorption dominates below \SI{360}{\nano\meter}.
    }
    \label{fig:abs_wbLS}
\end{figure}

The influence of primary fluor, 2,5-diphenyloxazole (PPO) on optical absorption was evaluated by comparing the attenuation and absorption coefficients of GdWbLS samples prepared with and without PPO. 
These measurements were conducted over the wavelength range of \SIrange{200}{800}{\nano\meter}, and the resulting absorption coefficients are shown in Fig.~\ref{fig:abs_wbLS}. 
The data reveal that PPO introduces distinct absorption features within its excitation band ($\lambda \lesssim \SI{360}{\nano\meter}$) but has negligible impact at longer wavelengths. 
This confirms that the inclusion of PPO does not compromise the long-wavelength transparency critical for photon transport in large-scale detectors.

It is important to note that photons absorbed by PPO within its excitation region are re-emitted at longer wavelengths with high efficiency. 
PPO exhibits a high fluorescence quantum yield, with a value of 94\% reported for deaerated cyclohexane solutions~\cite{ionescu_2005}, meaning that nearly all absorbed photons are re-emitted into the detectable region of the spectrum. 
This wavelength-shifting behavior enhances overall light collection by converting ultraviolet photons into the blue region, where photomultiplier tubes (PMTs) have maximum quantum efficiency.

\section{Fluorescence Excitation, Emission, and Time Profile}
\label{sec:fluorescence}

\subsection{Excitation and Emission}
\label{sec:excitation_emission}

The photoluminescence properties of GdWbLS were measured at room temperature using optically transparent samples placed in a quartz cuvette with a \SI{10}{\milli\meter} pathlength. 
Steady-state fluorescence spectra and photoluminescence decay times (fluorescence lifetimes) were measured with an Edinburgh Instruments FS5 spectrofluorometer. 
The detector of the spectrometer was positioned at a \SI{90}{\degree} angle relative to the excitation beam, ensuring that the sample followed the Beer–Lambert absorption geometry. 
The emitted fluorescence intensity is proportional to the product of the sample concentration, absorption coefficient, and quantum fluorescence yield. 
For high-purity GdWbLS, self-absorption of the light emitted over the \SI{10}{\milli\meter} optical path was negligible.

Excitation spectra were recorded over the wavelength range of \SIrange{200}{350}{\nano\meter}, while monitoring the peak fluorescence emission of the sample. 
Emission spectra were collected on \SIrange{330}{550}{\nano\meter} using the excitation wavelength corresponding to the maximum absorption. 
Fluorescence lifetimes were determined by the time-correlated single-photon count (TCSPC) technique. 
Pulsed excitation was provided by Edinburgh Instruments pulsed laser and LED sources at wavelengths of \SI{250}{\nano\meter} and \SI{340}{\nano\meter}, with a pulse repetition period of \SI{200}{\nano\second}. 
The emission monochromator was set to the peak emission wavelength of each sample to record the fluorescence intensity as a function of time following excitation. 

\begin{figure}[t]
    \centering
    \includegraphics[width=0.6\textwidth]{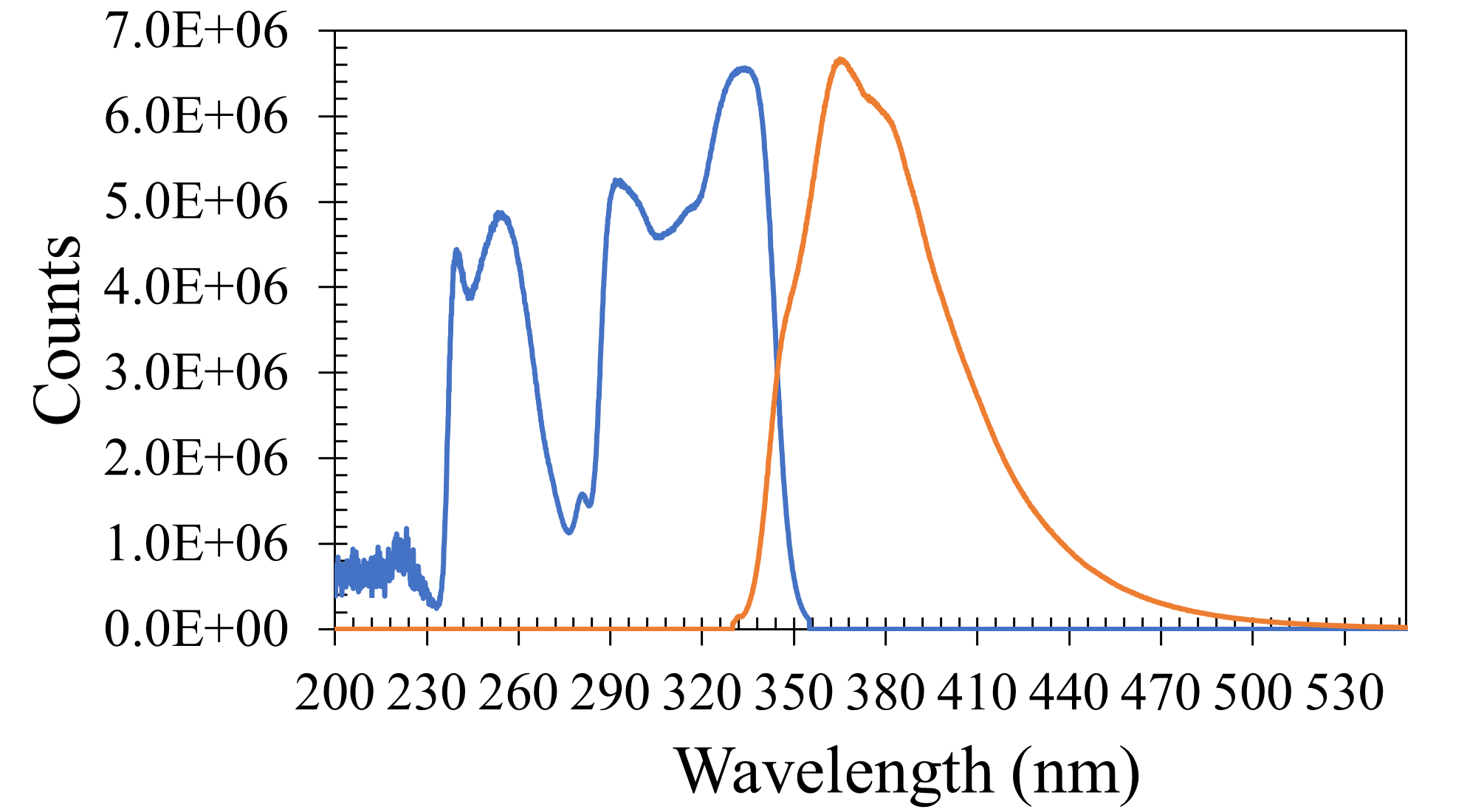}
    \caption{
    Photoluminescence spectra for a GdWbLS sample. 
    The excitation spectrum (blue) exhibits a broad region of overlapping excitation bands between \SI{230}{\nano\meter} and \SI{355}{\nano\meter}, while the emission spectrum (orange) shows a broad region between \SI{330}{\nano\meter} and \SI{550}{\nano\meter}, peaking near \SI{370}{\nano\meter}.}
    \label{fig:wbls_emi_exc}
\end{figure}

\begin{figure}[t]
    \centering
    \includegraphics[width=0.6\textwidth]{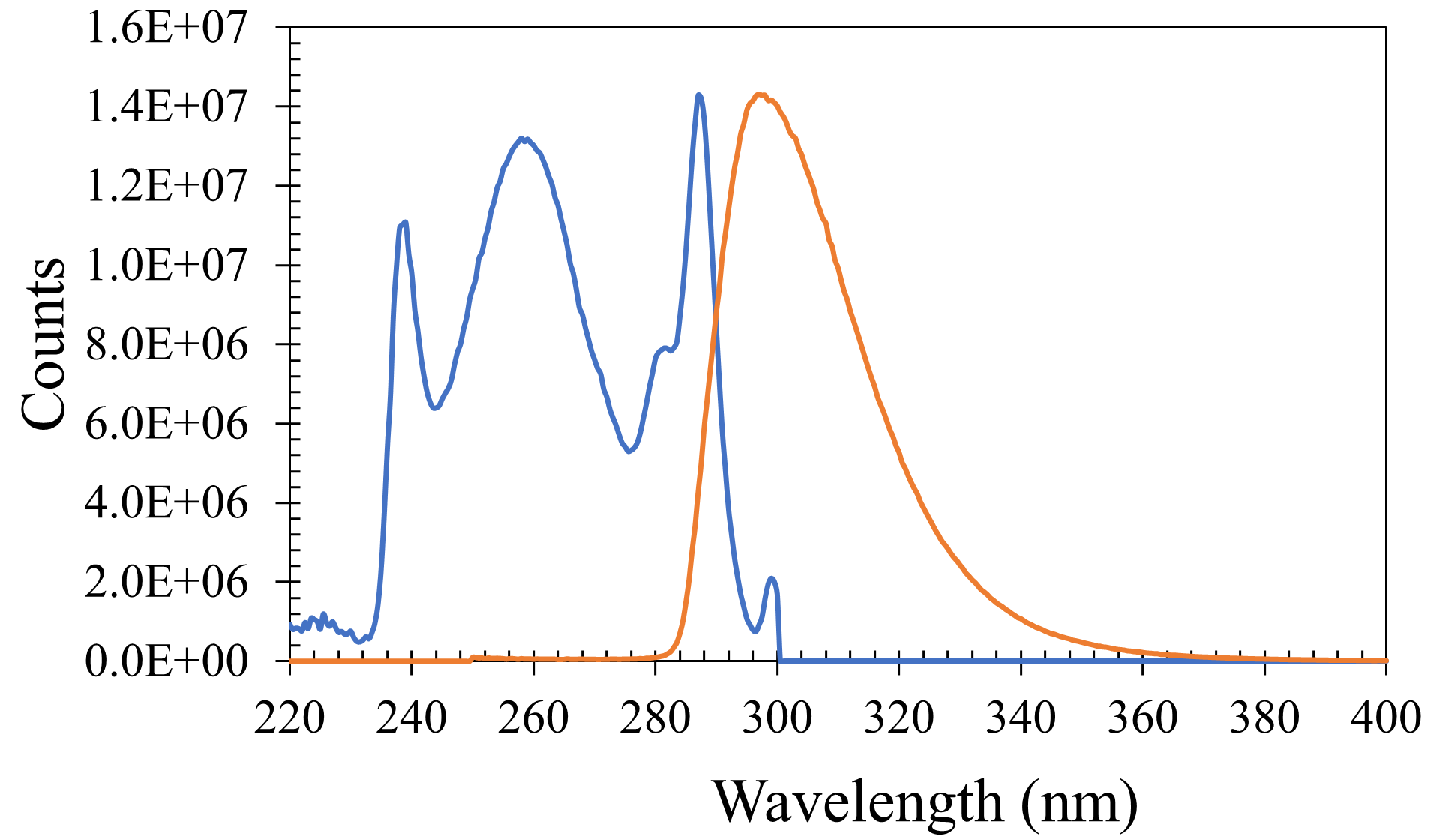}
    \caption{
    Photoluminescence spectra for a base WbLS sample (without PPO)~\cite{Sas2021}. 
    The excitation spectrum (blue) spans \SIrange{230}{300}{\nano\meter} with multiple peaks, while the emission spectrum (orange) extends from \SIrange{280}{360}{\nano\meter}, peaking near \SI{300}{\nano\meter}.}
    \label{fig:wbls_emi_exc_no_PPO}
\end{figure}

The luminescence characteristics of GdWbLS are mainly governed by the radiative emission of the fluor 2,5-diphenyloxazole (PPO). 
The excitation and emission spectra of the GdWbLS sample (Fig.~\ref{fig:wbls_emi_exc}) show broad overlapping features associated with the electronic energy levels of the organic molecular system. 
Excitation in the wavelength region between \SI{230}{\nano\meter} and \SI{355}{\nano\meter} produces characteristic PPO emission, with an intensity proportional to the amplitude of the excitation band. 
In comparison, the excitation and emission spectra of the base WbLS (without PPO) shown in Fig.~\ref{fig:wbls_emi_exc_no_PPO} exhibit broad overlapping features at shorter wavelengths, consistent with transitions of the solvent and surfactant components. 
The structure of the excitation band of both formulations shows similarity in the \SIrange{230}{290}{\nano\meter} region, indicating that energy transfer from the solvent to the PPO occurs through well-defined overlapping bands. 
The emission peak of the base WbLS at approximately \SI{300}{\nano\meter} overlaps with the ground-state absorption region of PPO, as seen in the excitation spectrum of the GdWbLS, confirming an efficient energy-transfer pathway.

The energy absorbed within GdWbLS is transferred between the molecular states, resulting in a population of the lowest singlet excited state ($S_{10}$) of PPO, from which fluorescence occurs. 
Two primary energy transfer mechanisms are possible within the scintillating phase: {Fischer resonance energy transfer (FRET)}~\cite{Forster:1948} and radiative re-emission. 
FRET involves dipole–dipole coupling between donor and acceptor molecules mediated by virtual photon exchange, whereas radiative transfer involves the emission and subsequent reabsorption of real photons. 
In both mechanisms, the emitted light ultimately appears at the fluorescence wavelength of PPO, as the excitation energy funnels into the radiative decay channel of PPO. 
The GdWbLS emission spectrum (Fig.~\ref{fig:wbls_emi_exc}) features a wide region extending from \SIrange{330}{550}{\nano\meter}, with the strongest intensity in the \SIrange{350}{440}{\nano\meter} band and a peak near \SI{370}{\nano\meter}, consistent with the PPO fluorescence. 
These results confirm that PPO serves as the primary wavelength shifter, converting ultraviolet scintillation photons into the blue region where photomultiplier tubes exhibit optimal quantum efficiency.

\subsection{Decay Time}
\label{time_profile}

\begin{figure}[ht!]
    \centering
    \includegraphics[width=0.8\textwidth]{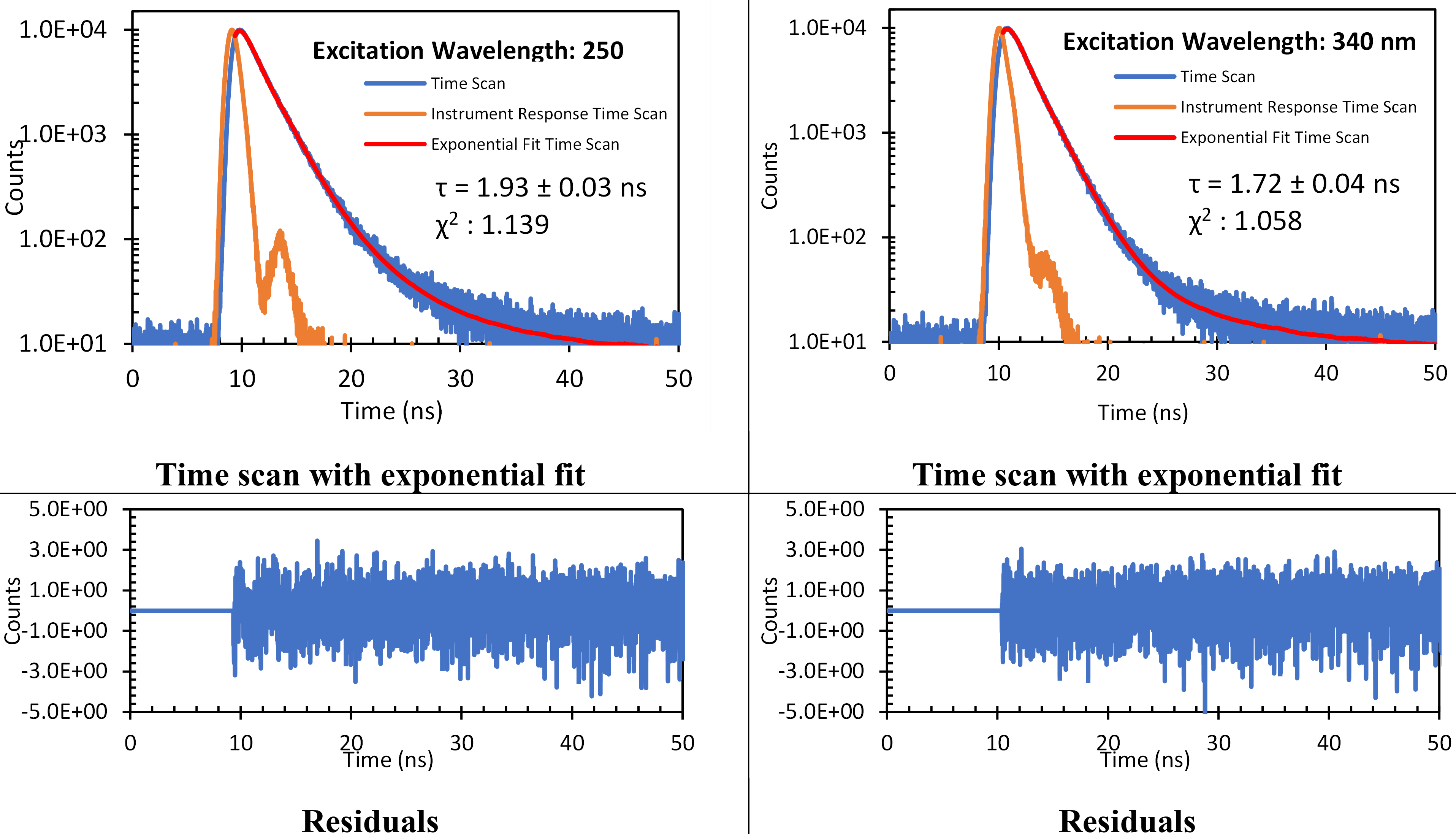}
    \caption{
    Photoluminescence decay curves for a GdWbLS sample excited at two different wavelengths. 
    The decay data were fitted with a multi-exponential function to estimate the amplitude-weighted fluorescence lifetime. 
    Excitation at \SI{340}{\nano\meter} (direct PPO excitation) produces a faster decay than excitation at \SI{250}{\nano\meter}, which includes solvent-to-fluor energy transfer contributions. The goodness of fit was evaluated using \(\chi^2\), which quantifies the uncertainty-weighted squared differences between the measured and calculated fluorescence decay curves across the fitted data points~\cite{Edinburgh2023Lifetimes}.
    }
    \label{fig:wbls_time}
\end{figure}

The fluorescence decay profiles for the GdWbLS samples are shown in Fig.~\ref{fig:wbls_time}. 
The photoluminescence decay curves were measured using the time-correlated single-photon counting (TCSPC) technique on the FS5 spectrofluorometer, which employs pulsed diode lasers to excite the sample and records the decay rate of the excited-state population with sub-nanosecond resolution. 
Previous studies have shown that PPO can be excited directly at wavelengths longer than \SI{280}{\nano\meter}. 
The excitation spectrum of GdWbLS exhibits distinct band structures peaking around \SIrange{250}{260}{\nano\meter}, which are attributed primarily to the solvent and surfactant components, while the bands at wavelengths longer than \SI{280}{\nano\meter} correspond to direct excitation of PPO molecules and to energy transferred non-radiatively from the solvent to PPO.

To extract the fluorescence lifetime of the GdWbLS, we fitted the decay curves using a multi-exponential model to account for multiple excitation pathways and energy transfer processes between molecular species. 
The fitted decay functions yielded average lifetimes that weighed the amplitudes, representing the effective fluorescence decay times for the mixture. 
Direct excitation of PPO at \SI{340}{\nano\meter} resulted in a shorter decay constant compared to excitation at \SI{250}{\nano\meter}, indicating that solvent-mediated energy transfer contributes an additional slower component to the overall emission decay.

The observed fluorescence lifetimes are consistent with the expected fast radiative decay of PPO (on the order of a few nanoseconds) superimposed with slower components arising from solvent–fluor interactions~\cite{Onken:2020pnv}. 

\section{Light Yield}

 We measure the light yield of the GdWbLS sample by comparing detailed simulations of our measurement setup with experimental data taken at the CHESS facility in Berkeley. The experimental setup, the simulation details, and the analysis procedure of this measurement follow exactly those described in Section 3 in Ref. \cite{Callaghan:2023oyu}. We reproduce the important details below, but leave some of the specifics to be described by reference. 

\subsection{Experimental Setup and Waveform Analysis}

\begin{figure}[ht!]
    \centering
    \includegraphics[width=0.6\textwidth]{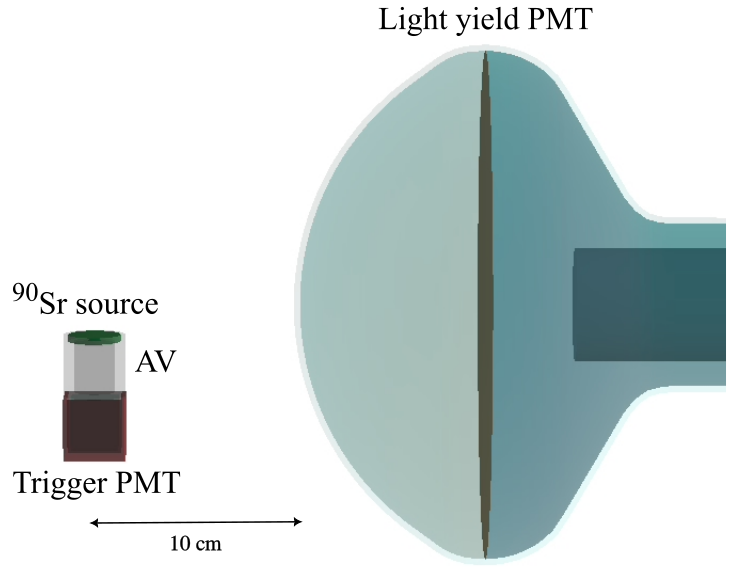}
    \caption{The light yield setup as visualized in the simulation software, \texttt{RAT-PAC}.}
    \label{fig:ly-setup}
\end{figure}

The scintillation light yield of the GdWbLS sample, using a source $^{90}$Sr $\beta$, was measured in the experimental setup shown in Figure \ref{fig:ly-setup}. This setup consists of an acrylic hollow vessel, 30~mm in diameter and height, that is filled with the GdWbLS sample. The $^{90}$Sr source is placed above the sample, with no acrylic between the source and the target. A 1-inch square H11934-200 Hamamatsu photomultiplier tube (PMT) is placed below the target and used to trigger the data-acquisition. Eljen Technology EJ-550 optical grease is used to couple the acrylic vessel to the PMT trigger. An R7081-100 10-inch Hamamatsu PMT (referred to as the `light yield PMT') is placed 10~cm from the source and is used to measure the light yield. The signals from the PMTs are digitized on a CAEN V1742 digitizer, sampling at 2.5 GHz for 1024 samples.

The digitized waveforms for both the light yield and the trigger PMTs are processed using offline analysis code. The PMT waveform with light yield is integrated in a 120~ns window, centered around the peak of the PMT pulse, to produce a charge distribution. The window size was selected to be long enough to integrate over the entire scintillation light time-profile. The baseline of the waveforms is identified using a 120~ns pre-trigger window. This charge distribution is the variable that is compared between the data and simulation to extract the total scintillation light yield.

\subsection{Simulations and Calibration}\label{sec:simulation}

A detailed Monte Carlo (MC) simulation is used to model the experimental setup and extract a total scintillation yield. The MC is generated using \texttt{RAT-PAC} \cite{ratpac}, a \texttt{Geant-4} \cite{GEANT4:2002zbu} based simulation package that models the production, propagation, and detection of photons through easy-to-construct geometries. The photomultiplier tubes are simulated as full 3D objects, with quantum efficiencies, transit timing, and dark-rates measured on the bench-top or provided by the manufacturer. The entire DAQ chain, including digitization, is simulated, and analysis code identical to that used to process the data is used to process the simulation. 

As the electrons produced by the $^{90}$Sr source pass through the GdWbLS, they create scintillation and Cherenkov light. The total amount of scintillation light emitted by a liquid scintillator under excitation, $L$ is described in our simulation software by Birk's law: 

\[
\frac{dL}{dx} = \frac{S\, \frac{dE}{dx}}{1 + k_B \frac{dE}{dx}}
\]
where $dE/dx$ is the specific energy loss per unit pathlength, $k_B$ is the material-specific Birks' constant that describes the non-linear behavior of $L$ with $E$, and $S$ is the scintillation efficiency. We choose to use a value of $k_B$ identical to the one measured for other water-based scintillators in \cite{Callaghan:2023oyu}; however, the precise value has little impact on our work as ${1 + k_B \frac{dE}{dx}}\approx 1$ for these low energy electrons. The simulation of the optical properties of the GdWbLS also includes absorption and re-emission of PPO. The re-emission wavelength spectrum is measured for other WbLS materials in \cite{Onken:2020pnv}. More details on the simulations are provided in Refs. \cite{Callaghan:2023oyu,Kaptanoglu:2021prv}.

In particular, from the $^{90}$Sr decay chain, we only simulated the higher energy $^{90}$Y decay, which contributes the majority of the events in our datasets. However, this means that we need to remove some of the low energy events, which we achieve with a selection on the PMT charge described in Section \ref{sec:ly-analysis}.

\begin{figure}
    \centering
\includegraphics[width=0.6\textwidth]{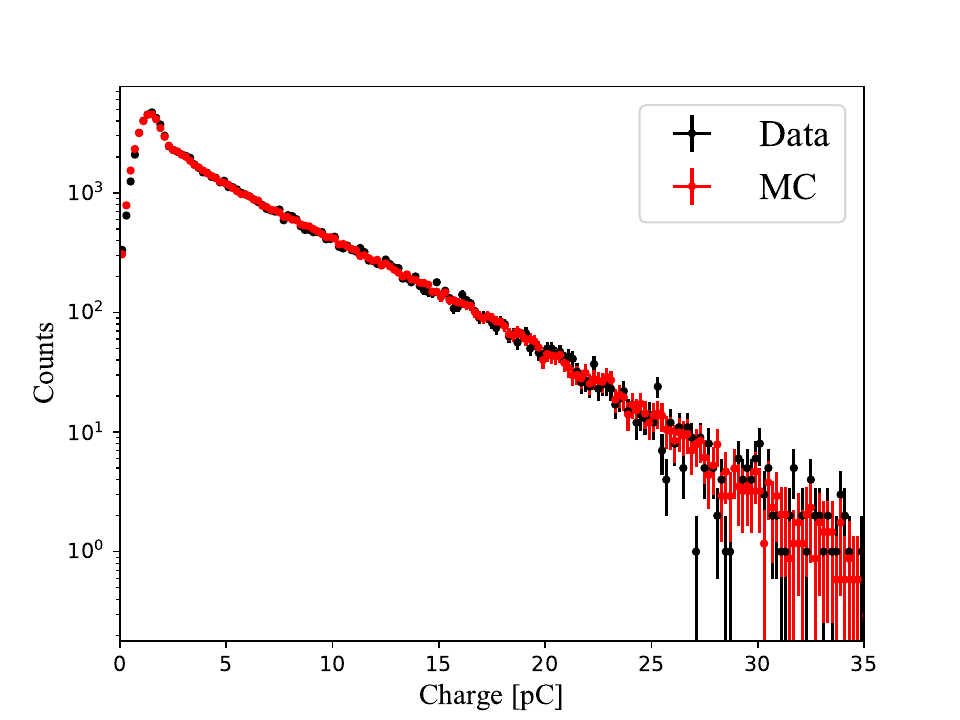}
    \caption{The comparison between the water data and simulation with a calibrated efficiency scaling of 63.4\%. The $\chi^{2}/\rm{ndf}$ is 162.3/175.}
    \label{fig:ly-calib}
\end{figure}

The PMT response is calibrated by first collecting data with a low-intensity pulsed LED. This data is used to calibrate the single photoelectron (SPE) pulse-shape and pulse-sizes. Afterward, we collect data while the acrylic vessel is filled with water. This provides a sample of Cherenkov light that is used to calibrate the overall PMT detection efficiency. This efficiency scaling accounts for unmodeled inefficiencies such as PMT collection efficiency. In general, a value of $63.4 \pm ^{5.5}_{5.2}$\% is measured, as detailed in \cite{Callaghan:2023oyu} for the efficiency scaling of this PMT. The comparison between the water data and the simulation, with this calibrated efficiency scaling applied to the simulation, is shown in Figure \ref{fig:ly-calib}.

\subsection{Data Analysis}\label{sec:ly-analysis}

In our simulation, we vary the value of the scintillation efficiency $S$ and compare the charge of the PMT light yield between the simulation and the data. The charge is compared by binning the data and simulation and computing a $\chi^{2}$ between the two. The distribution of $\chi^{2}$ values as a function of the light yield is then fitted to a quadratic to extract the best-fit light yield. 

In order to compare the PMT charge distribution in the data and the MC, a charge cut is applied to both to remove the $^{90}$Sr decays in the data. The value of the charge cut is selected by identifying the charge at the end point of the $^{90}$Sr decays in the simulation. This endpoint depends on the simulated value of $S$, and therefore we employ cut values well above the predicted endpoint $^{90}$Sr (for the largest simulated value of $S$). For the GdWbLS we use a charge cut of 6.0 pC, which very roughly converts to around 3 PE. 

\begin{figure}[ht!]
    \centering
    \includegraphics[width=0.45\textwidth]{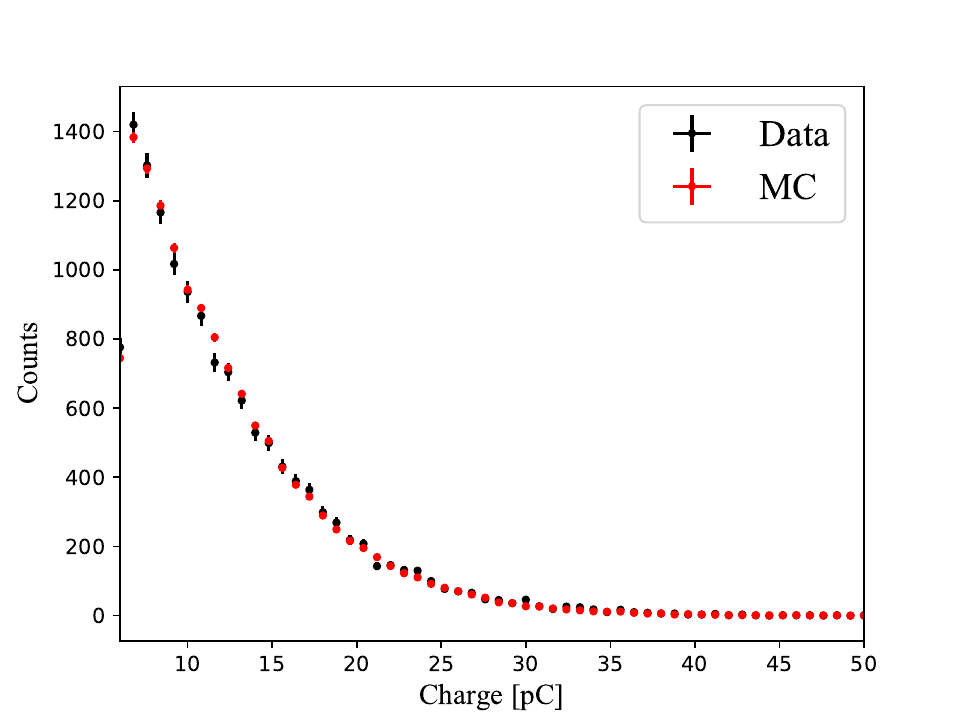}
\includegraphics[width=0.45\textwidth]{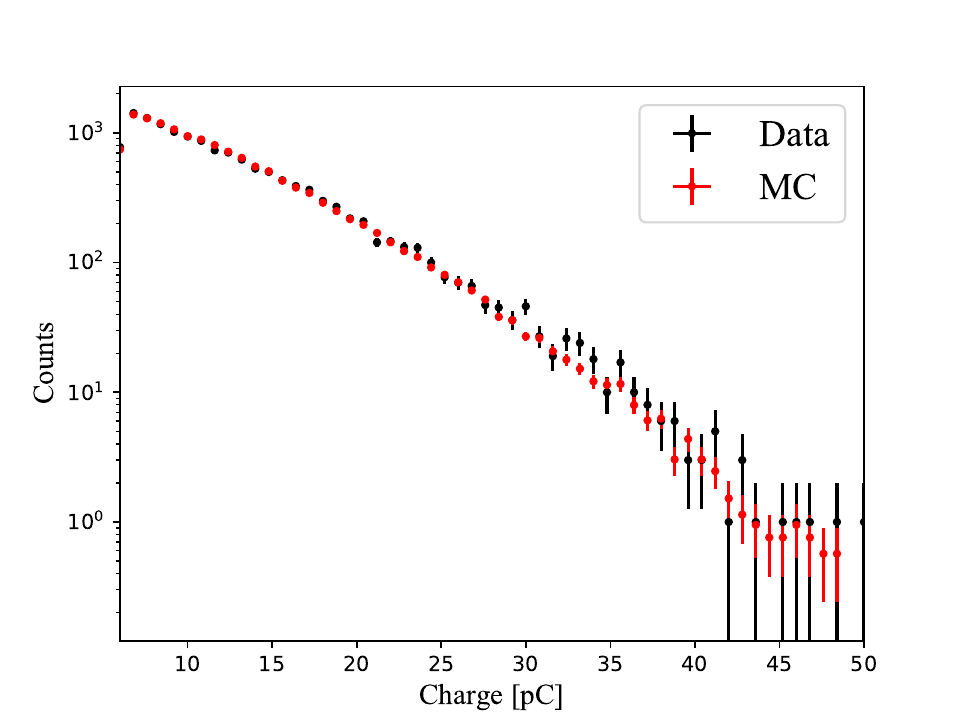}
    \caption{The comparison between the data and MC for the simulation with the value of S closest to the best-fit scintillation light yield ($S = 105$ photons/MeV). The comparison is provided in linear (left) and log (right) scale.}
    \label{fig:ly-result}
\end{figure}

Figure \ref{fig:ly-result} shows the comparison of the GdWbLS light yield data and simulations. The $\chi^{2}/\rm{ndf}$ for this result with $S=105$ photons/MeV is 45.8/52. Using the procedure outlined in Section \ref{sec:ly-analysis} the best-fit light yield is 106 $\pm$ 3 (stat.) $\pm$ 10 (syst.). The systematic uncertainty estimation is described in detail in \cite{Callaghan:2023oyu} and is dominated by uncertainty in the PMT efficiency.   

\section{Chemical Stability}

\begin{figure}[ht!]
    \centering
    \includegraphics[width=0.6\textwidth]{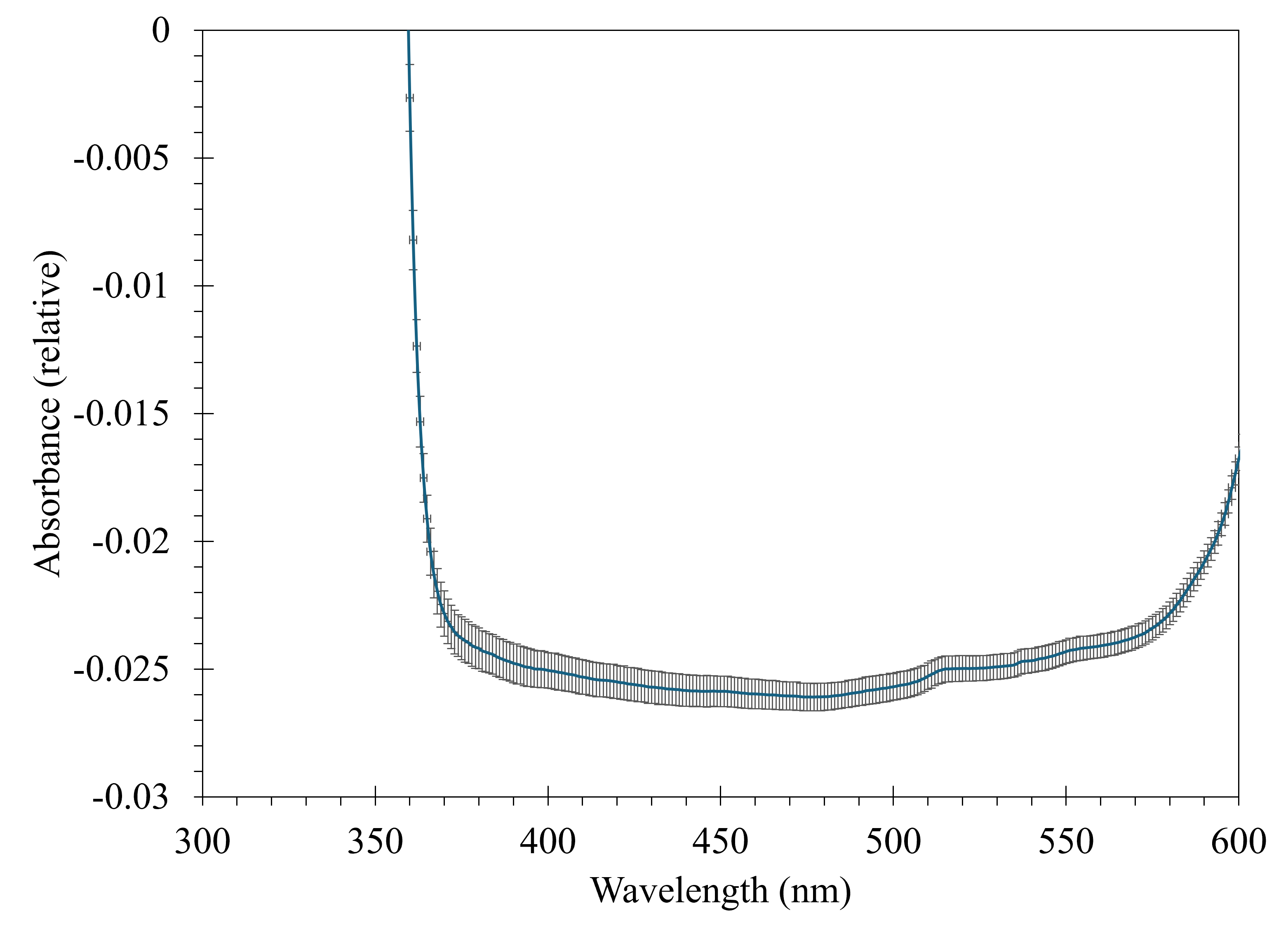} 
    \caption{Optical stability of GdWbLS monitored using UV spectrometry from 2022 to 2024. The curve represents the average of periodic optical measurements over this period, with a relative uncertainty of 3\% determined from their standard deviation.}
    \label{fig:wbls_uv_stability}
\end{figure}

\begin{figure}[ht!]
    \centering
    \includegraphics[width=0.6\textwidth]{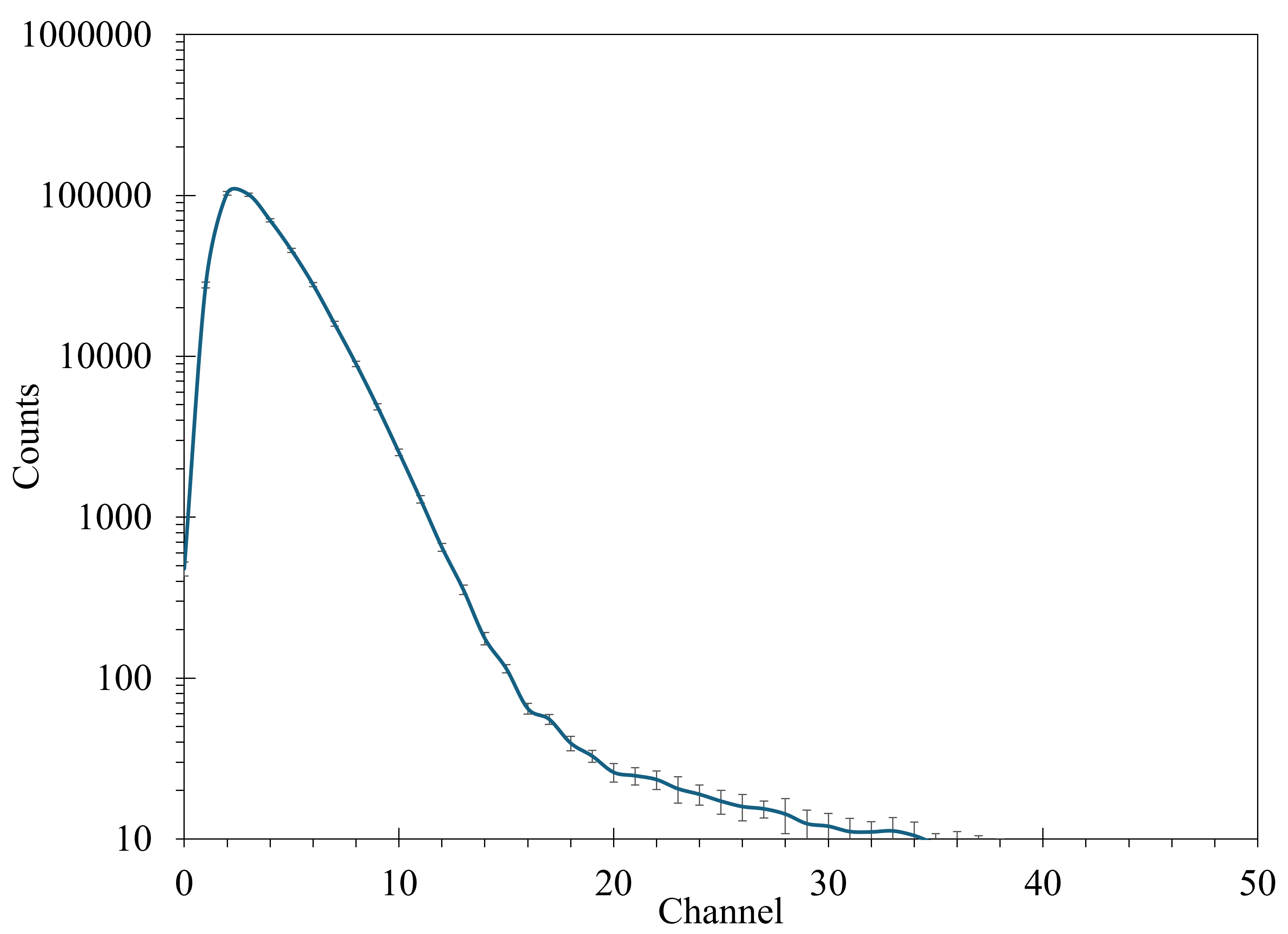} 
    \caption{Light-yield stability of GdWbLS monitored using a coincidence counter from 2022 to 2024. The curve represents the average of periodic light-yield measurements over this period, with a relative uncertainty of 2\% determined from their standard deviation.}
    \label{fig:wbls_ly_stability_ave}
\end{figure}

The stability of the GdWbLS formulation was evaluated through long-term bench-top monitoring as a function of the time since production. Its optical and scintillation stability is presented in Figs.~\ref{fig:wbls_uv_stability} and~\ref{fig:wbls_ly_stability_ave}, respectively. 
Over a continuous monitoring period of three years, the GdWbLS exhibited consistent performance with no measurable degradation in either optical transparency or light yield.

This stability has also been validated through large-scale operations in the one-ton WbLS testbed~\cite{BNL1t2024} and in the SANDI detector within the ANNIE experiment~\cite{SANDI:2024}. 
The same WbLS formulation deployed in both systems did not demonstrate deterioration in transparency or scintillation performance over extended experimental periods. 
In the one-ton testbed, light-yield measurements confirmed consistent scintillation behavior for the 1\% WbLS mixture, with variations better than 2\%, yielding a scintillation light output of 
$127 \pm 9~(\mathrm{syst.}) \pm 8~(\mathrm{stat.})$~photons / MeV for minimum-ionizing particles. 
The SANDI detector further confirmed the robustness of the WbLS under realistic experimental conditions, including transport, storage, deployment, and long-term beam operation.

In addition, an increase in the detected number of photoelectrons was observed in the WbLS-filled SANDI detector, compared to water, for through-going muons, Michel electrons from muon decays, and beam-induced neutrino interactions. 
These observations demonstrate the enhanced photon yield and long-term operational stability of WbLS relative to water and confirm the suitability of this formulation for sustained use in large-scale neutrino detection experiments.

\section{Summary and Outlook}

We have formulated and characterized a liquid scintillator based on water doped with gadolinium using a mixture of 1\% scintillating components, modified from detergent-based surfactants, dispersed in water doped with Gd. The stability of the GdWbLS formulation has been demonstrated through continuous laboratory monitoring and multiple scale-up deployments. The total light yield shows an enhancement in both the bench-top and prototype measurements. The scintillation light yield is measured as {$106 \pm 10~(\mathrm{syst.}) \pm 3~(\mathrm{stat.})$}~photons / MeV in this work, in agreement with {$127 \pm 9~(\mathrm{syst.}) \pm 8~(\mathrm{stat.})$}~photons / MeV for muons obtained from the previously deployed 1-ton testbed. The {scalability} of GdWbLS has been confirmed by consistent optical and light-yield performance across volumes ranging from a few tens of milliliters to multi-ton prototype deployments, as demonstrated in the 1-ton Testbed and SANDI/ANNIE experiments.

Optical attenuation in GdWbLS is dominated by elastic scattering in the visible wavelength range, as shown in Figures~\ref{fig:scat_wbls} and~\ref{fig:abs_wbLS}. At $\lambda = \SI{430}{\nano\meter}$, the absorption and scattering coefficients are \SI{0.000142}{\per\centi\meter} and \SI{0.0004}{\per\centi\meter}, respectively, corresponding to an absorption length of approximately \SI{70}{\meter} and a scattering length of \SI{25}{\meter}. These values demonstrate the favorable optical performance of GdWbLS, supported by its 99\% water content and the use of high-purity scintillator components subjected to additional purification before synthesis. Adding PPO reduces the absorption length near its excitation region but does not measurably affect the scattering properties. This reduction in absorption length within the excitation band of the fluor does not imply photon loss; rather, it reflects the Förster resonance energy transfer process, whereby solvent emission light is transferred non-radiatively to the fluor, resulting in emission at longer wavelengths detectable by photomultiplier tubes.


This work represents an advance in the development of GdWbLS, demonstrating that the medium can accommodate metallic isotope loading (e.g., gadolinium, but not limited to) while maintaining photon yield and attenuation length with an adjustable timing profile and excellent chemical stability, key properties for large-scale detectors. The results presented here are consistent with previous measurements from both bench-top and prototype systems, establishing a robust foundation for future kiloton-scale applications. Such detectors are capable of simultaneously distinguishing Cherenkov and scintillation signals, thereby enabling particle-direction reconstruction while achieving a low threshold typical of scintillator detectors.

With a proven recirculation and purification system, including an integrated nanofiltration unit adapted for industrial applications, the GdWbLS can be continuously circulated and purified in situ. The liquid can be separated into organic and aqueous phases for individual purification, such as SEA ion-exchanging and Gd-water processing, and recombined via the sequential mixing system within the recirculation loop that feeds back to the detector vessel. A feasibility demonstration to validate the optical stability and light-yield consistency of GdWbLS on the kiloton scale is currently being conducted using the 30-ton demonstration at BNL~\cite{BNL30t2026}, with potential future studies in the planned BUTTON detector at the Boulby Underground Laboratory (UK)~\cite{Bae2026BUTTON30}.

\acknowledgments

The work conducted at Brookhaven National Laboratory was supported by the U.S. Department of Energy under Contract No. DE-SC0012704. The work conducted at Lawrence Berkeley National Laboratory was supported by the U.S. Department of Energy under Contract No. DE-AC02-05CH11231. This project was funded by the U.S. Department of Energy, the National Nuclear Security Administration, the Office of Defense Nuclear Nonproliferation Research and Development (DNN R\&D).

\bibliographystyle{unsrt}
\bibliography{biblio}

\end{document}